\documentclass[letterpaper,10pt,twoside]{article}
\usepackage[letterpaper,margin=1in,headheight=14pt,headsep=13pt]{geometry}
\usepackage{amsmath,amsthm,amssymb,booktabs,array,fancyhdr,xcolor}
\definecolor{refblue}{rgb}{0.04,0.20,0.68}
\definecolor{citegreen}{rgb}{0.07,0.39,0.08}
\usepackage[colorlinks,linkcolor=refblue,citecolor=citegreen,urlcolor=refblue,
  pdfauthor={Kai Han and Pinyan Lu},
  pdftitle={Improved Budget-Feasible Mechanisms for Submodular Valuations: Beating 4 Deterministically in Linear Time}]{hyperref}
\makeatletter
\renewcommand{\section}{\@startsection{section}{1}{0pt}{-3.3ex plus -.7ex minus -.2ex}
  {1.6ex plus .2ex}{\normalfont\large\bfseries}}
\renewcommand{\subsection}{\@startsection{subsection}{2}{0pt}{-2.8ex plus -.7ex minus -.2ex}
  {1.2ex plus .2ex}{\normalfont\normalsize\bfseries}}
\makeatother
\newtheorem{lemma}{Lemma}
\newtheorem{theorem}{Theorem}
\newcommand{\upsc}[1]{\textnormal{\textsc{#1}}}
\newcommand{\Ran}{\upsc{UnifiedRanBFM}}
\newcommand{\Det}{\upsc{UnifiedDetBFM}}
\newcommand{\Pricing}{\upsc{Pricing}}
\newcommand{\N}{\mathcal N}
\newcommand{\E}{\mathbb E}
\newcommand{\At}{\widetilde A}
\newcommand{\us}{u^*}
\newcommand{\ee}{\mathrm e}
\newcommand{\Opt}{\upsc{Opt}}
\newcommand{\algline}[2]{\makebox[1.6em][r]{\scriptsize #1}\hspace{.65em}#2\par}
\newcommand{\ind}{\hspace*{1.35em}}
\newenvironment{pseudocode}[2]{\par\begin{minipage}{\linewidth}\hrule height .85pt\smallskip
  \noindent\hspace{.65em}\textbf{Algorithm #1.}\enspace #2\par\smallskip\hrule\smallskip
  \small\setlength{\parindent}{0pt}\setlength{\parskip}{1.2pt}\raggedright
}{\par\smallskip\hrule height .85pt\end{minipage}\par}
\begin{document}
\thispagestyle{empty}
\begin{center}
  {\fontsize{13.6}{16.5}\selectfont\bfseries Improved Budget-Feasible Mechanisms for Submodular Valuations:\\
  Beating 4 Deterministically in Linear Time\par}
  \vspace{1.7em}
  Kai Han and
  Pinyan Lu\par
  \vspace{.8em}
  {\small School of Computing and Artificial Intelligence, Shanghai University of Finance and Economics\\
  Shanghai, 200433, PR China\\
  \texttt{hankai@mail.shufe.edu.cn, lu.pinyan@mail.shufe.edu.cn}\par}
\end{center}

\medskip
\begin{quotation}
\small\noindent\textbf{Abstract.}\enspace
The problem of designing budget-feasible mechanisms (BFMs) for submodular valuation
functions has been extensively studied for more than a dozen years. In this NP-hard problem, a buyer
aims to procure goods or services from multiple strategic sellers under a fixed budget, with the goal
of maximizing a submodular valuation function. For monotone submodular valuations, a randomized mechanism
proposed at WINE 2018 achieved an approximation guarantee of $4$ in exponential time. A central
question is whether there exists a truthful BFM with an approximation guarantee better than
$4$, even without any computational constraints. In this paper, we present truthful deterministic
and randomized BFMs that both achieve an approximation guarantee of $3.796$ in linear time.
For non-monotone submodular valuations, the randomized and deterministic mechanisms achieve
guarantees of $9.735$ and $9.765$, respectively.

\noindent
Our randomized BFM adopts the descending clock auction paradigm. It combines a logarithmic
potential function with random sampling, allowing sellers who accept their prices to be selected
as candidate winners with a prescribed probability. A sharper estimate of the value lost when
sellers reject their prices allows us to choose the parameters by a few elementary inequalities.
This analysis also inspires a two-stage pricing technique for our deterministic BFM. The first stage
keeps each candidate set affordable, while the second uses the same logarithmic potential as the
randomized mechanism. When the budget is exceeded, we compare the most recently added sellers
with a few alternatives that retain some or all of the first-stage sellers.
\end{quotation}

\section{Introduction}

Due to its wide applications in various areas such as crowdsourcing~\cite{3,12,18,21,28}, influence
maximization~\cite{27}, recommender systems~\cite{10}, federated learning~\cite{29}, and collective
decision making~\cite{20}, the problem of designing Budget-Feasible Mechanisms (BFMs) for
submodular valuations has garnered considerable attention over the past fifteen years, beginning
with the seminal work of~\cite{26}. In this problem, there is a single buyer and a set $\mathcal N$
of sellers. Each seller $u\in\mathcal N$ can provide a good or service at a private cost $c(u)$.
The buyer aims to select a subset $S\subseteq\mathcal N$ of sellers, compensating their costs
within a budget constraint $B$, to maximize a submodular valuation function $f(S)$. If the costs of
the sellers are known, this problem degenerates into the celebrated \emph{submodular knapsack}
problem~\cite{19}, which is NP-hard. However, since the sellers' costs are unknown and they may
tell lies to maximize their own utilities, we are faced with the additional challenge of guaranteeing
the \emph{truthfulness} of the sellers---i.e., each seller should maximize their utility by behaving
truthfully. With this additional challenge, designing a BFM with a provable performance guarantee is
far more challenging than the submodular knapsack problem.

Since the problem of designing BFMs is NP-hard even without considering truthfulness, achieving strong
approximation guarantees has been a central objective in this line of research. For example, \cite{26}
achieved a $117.7$-approximation for monotone submodular valuations, which was later improved to
$7.91$ by~\cite{9}. The work of~\cite{17,18} further advanced the state of the art by proposing a
$5$-approximation mechanism with polynomial-time complexity and a $4$-approximation mechanism with
exponential-time complexity. The latter result provides our benchmark.

Note that all the aforementioned budget-feasible mechanisms are randomized, with their performance
guarantees holding in expectation. However, randomized mechanisms have been criticized
by some researchers for lacking practicality, as it can be difficult to verify whether the resulting outcome is
truly a consequence of the prescribed randomization~\cite{4,5}. As a result, there has been growing interest in
designing more practical, deterministic, and efficient BFMs~\cite{4,5,14,15}. Among these, the studies of~\cite{14,15}
achieve a deterministic approximation ratio of $4.45$ for monotone submodular valuations.
Nonetheless, this approximation guarantee remains significantly weaker than the $4$-approximation achieved
by the randomized mechanisms of~\cite{17,18}.

The exponential running time of the $4$-approximation of~\cite{17,18} raises the question of
how much of the difficulty is due to the requirement of truthfulness.
Without the truthfulness constraint, the BFM design problem reduces to the classical submodular knapsack
problem, which can be solved optimally in exponential time. Meanwhile, although the work of~\cite{9} establishes
lower bounds of $2$ and $\sqrt{2}+1$ for truthful randomized and deterministic BFMs with additive valuation
functions (a special case of monotone submodular valuations), it remains unclear whether these bounds are
tight for general monotone submodular valuations. This raises a central open problem.
\emph{Does there exist a truthful BFM $\mathcal A$ (even without any constraints on computational complexity)
for monotone submodular valuations with an approximation guarantee strictly better than $4$?}
Furthermore, if we incorporate practical considerations---as emphasized in~\cite{4,5,14,15}---the problem
becomes even more compelling, as one might additionally require that $\mathcal A$ be polynomial-time
or even deterministic.

So far, all our discussions have focused on monotone submodular valuations. However, similar challenges
arise in the context of non-monotone submodular valuations. Among the existing studies on BFMs for non-monotone submodular valuations~\cite{1,2,4,5,14,15,16},
the randomized mechanism of~\cite{15} achieves a factor of $11.67$ and the deterministic mechanism
of~\cite{5} achieves a factor of $64$. Both use techniques that differ from those used for monotone
submodular valuations. Can these approximation guarantees be improved and the large performance gap
between randomized and deterministic BFMs be narrowed?

\subsection{Our Contributions}

In this study, we propose a randomized BFM dubbed \Ran{} and a deterministic BFM dubbed
\Det{}. Our main contributions are as follows.
\begin{list}{(\arabic{enumi})}{\usecounter{enumi}\setlength{\leftmargin}{1.7em}\setlength{\itemsep}{.15em}\setlength{\parsep}{0pt}}
\item Both \Ran{} and \Det{} achieve approximation guarantees of $3.796$ for monotone
submodular valuations. Therefore, they break the aforementioned long-standing approximation barrier of
$4$. Note that \Det{} is deterministic and hence guarantees its performance
ex post, as do the BFMs in~\cite{4,5}.
\item Both \Ran{} and \Det{} are unified, truthful, and linear-time BFMs, making
them practical. Here, ``unified'' means that they can handle both monotone and non-monotone submodular
valuations. This differs from the literature (e.g.,~\cite{1,4,15,18}), which typically adopts distinct designs
for monotone and non-monotone submodular valuations.
\item For non-monotone submodular valuations, \Ran{} achieves an approximation guarantee of
$9.735$, while \Det{} achieves a slightly higher approximation guarantee of $9.765$. Both of
these significantly improve upon the ratios of $11.67$ (for randomized BFMs) and $64$
(for deterministic BFMs) reported in~\cite{15} and~\cite{5}, respectively.
\end{list}

\noindent\emph{Construction of Our BFMs.}\enspace
The design of our BFMs is inspired by the budget-feasible clock auctions
proposed in~\cite{4,5,14,15}. In the clock auction framework of~\cite{22}, there are multiple rounds in
which each seller is offered non-increasing prices over time. A seller exits the auction as soon as they reject
an offered price, and the winners are selected from the set of remaining active sellers in the final round.
This feature allows us to focus on the design of the pricing rule. As in the budget-feasible clock
auctions of~\cite{4,5,14,15}, the choice of prices is crucial to the approximation guarantee. We
use random sampling and potential functions to bound the value lost when sellers are discarded.

Roughly speaking, our randomized clock auction \Ran{} operates as follows. It processes
eligible sellers sequentially, using a price determined by a potential function---a logarithmic
function parameterized by $\alpha$ and $\rho$. A seller who accepts such a price becomes a candidate
winner only with probability $\theta$. The value of $\theta$ can be adjusted to accommodate either monotone
or non-monotone submodular valuations, thereby making \Ran{} a unified mechanism. Finally, if the total
value of the candidate winners is insufficient, \Ran{} returns, with some probability, the single seller
with the highest value. Otherwise, it returns a subset of the candidate winners whose total payment does not
exceed the budget. The potential function allows us to bound both the value of the discarded candidates
and the marginal contributions of the sellers who reject their prices.

We choose the parameters $\alpha$, $\rho$, and $\theta$ by considering both the loss due to
rejected offers and the loss due to the budget constraint. This suggests a derandomization
technique based on two-stage pricing. Initially we offer prices proportional to marginal gains
at a rate that depends on the current value of the candidate set. Once a candidate set reaches
the value of the top individual seller, we switch to the logarithmic potential function.
This yields the deterministic mechanism \Det{}, which achieves nearly the same performance
guarantees as \Ran{}.

\subsection{Other Related Work}

Besides prior-free BFMs for submodular valuations, there also exist BFMs designed for other valuation
functions, including additive, XOS, and subadditive valuations, as well as BFMs under the Bayesian
setting~\cite{3,4,6,7,9,11,13,23,24,26}. Since we focus on the prior-free setting in this paper, we only
briefly review some results on prior-free BFMs.

For additive valuation functions, \cite{13} proposes a randomized BFM that achieves a tight $2$-approximation.
For XOS and subadditive valuation functions, \cite{26} shows that it is impossible to achieve an approximation
guarantee better than $\sqrt n$ using value oracle queries. Consequently, existing BFMs for these valuation classes
rely on more powerful demand oracle queries. In particular, \cite{23} proposes a $28$-approximation for XOS
valuations, and~\cite{24} proposes an $O(\log\log n)$-approximation for subadditive valuations, both achieved by
polynomial-time BFMs using demand oracles. The work of~\cite{7} proves the existence of an $O(1)$-approximation
prior-free BFM for subadditive valuations, although constructing such a mechanism in polynomial time
remains an open problem.

There are also studies that design BFMs under additional assumptions, particularly the ``large market''
model, where the contribution of any single seller to the objective function is negligible, or the ratio of the
maximum individual cost to the total budget $B$ approaches zero~\cite{3,17,18,25}. Under these assumptions,
some works present truthful BFMs for monotone submodular valuations with approximation guarantees
strictly below $4$~\cite{3,17}. However, the mechanisms proposed in these studies do not apply to our setting,
as we adhere to the original BFM model introduced in the seminal work of~\cite{26}, without any additional
assumptions.

\section{Preliminaries}

In the Budget-Feasible Mechanism (BFM) design problem, the goal is to select a subset $S\subseteq\mathcal N$
of sellers from a ground set $\mathcal N$ on behalf of a buyer with a budget $B>0$, in order to maximize the buyer's
valuation $f(S)$. Each seller $u\in\mathcal N$ has a private cost $c(u)>0$, and the buyer must compensate
the selected sellers by making payments $p(u)$ for each $u\in S$, such that
$p(S)\triangleq\sum_{u\in S}p(u)\le B$. As a result, each seller $u\in S$ obtains a utility of $p(u)-c(u)$,
while each seller in $\mathcal N\setminus S$ receives zero utility. We consider the \emph{prior-free}
setting, where there is no prior knowledge about the sellers' costs. Since sellers may misreport their costs
to maximize their utility, the BFM must satisfy two key properties. \emph{Individual rationality (IR)}
requires that each truth-telling seller receive a non-negative utility. \emph{Truthfulness} requires that
each seller maximize their utility by reporting their true cost. Let $O$ maximize $f(O)$ subject to $\sum_{u\in O}c(u)\le B$ and let $\Opt=f(O)$.
An approximation factor $r$ means that $\Opt\le r f(S)$ for a deterministic BFM and
$\Opt\le r\,\E[f(S)]$ for a randomized BFM, for each fixed instance under truthful reporting.
The randomized approximation guarantee is in expectation. Budget feasibility and individual
rationality hold for every realization of the randomness.

Throughout this paper, we assume the valuation function $f(\cdot)\colon 2^{\mathcal N}\to\mathbb R_{\ge 0}$
is \emph{submodular}, meaning it satisfies the following diminishing returns property
\begin{equation}\label{eq:diminishing}
  f(X\cup z)-f(X)\ge f(Y\cup z)-f(Y),\qquad
  \text{for all } X\subseteq Y\subseteq\mathcal N,\ z\in\mathcal N\setminus Y.
\end{equation}
Furthermore, if $f(Y)\ge f(X)$ for all $X\subseteq Y\subseteq\mathcal N$, we say that $f(\cdot)$ is
\emph{monotone}. Otherwise, it is \emph{non-monotone}. We adopt the \emph{value oracle model}, in which
a value oracle returns the value $f(X)$ for any queried subset $X\subseteq\mathcal N$. Under this model,
the efficiency of a BFM is typically measured by the number of value oracle queries it performs. For
simplicity, we denote the value $f(Y\cup x)-f(Y)$ by $f(x\mid Y)$, and refer to it as the \emph{marginal gain}
of $x$ with respect to $Y$, for all $x\in\mathcal N$ and $Y\subseteq\mathcal N$. We write $f(u)$ for $f(\{u\})$ and omit braces around singletons in set expressions.

We will consider deterministic BFMs that are based on a (descending) clock auction paradigm described
as follows. Initially, all sellers are active. In each round $t$, every active seller $u\in\mathcal N$ is offered
a price $p_t(u)$ such that $p_t(u)\ge p_{t'}(u)$ for all $t\le t'$. A seller becomes inactive upon rejecting
a price and remains inactive thereafter. The auction ends at some round $T$, and a subset $S$ of the
remaining active sellers is selected as winners. Each $u\in S$ is paid their last offered price $p_T(u)$,
with $\sum_{u\in S}p_T(u)\le B$. We use $p(u)$ for the price offered to $u$ after the following preliminary step.
Only winners receive their offered prices. For any set of candidates $X$, $p(X)$ denotes the sum
of their offers, which may exceed $B$ before the winners are chosen.

First screen sellers at price $B$, retaining all who accept. This step is unnecessary if all
costs are known to be at most $B$. Under truthful reporting it removes no seller in $O$.
Henceforth $\mathcal N$ denotes the remaining ground set. If it is empty, return $\varnothing$.
Otherwise let $\us\in\arg\max_{u\in\N}f(u)$ and $V=f(\us)$. If $f(\varnothing)\ge V$,
return $\varnothing$, which is optimal by~\eqref{eq:diminishing}. In the remaining cases
$V>0$. Write
\[
  v(X)=f(X)/V,\qquad b=v(\varnothing),\qquad \pi(u)=p(u)/B,\qquad
  \pi(X)=\sum_{u\in X}\pi(u).
\]
Thus $0\le b<1$. Every positive normalized marginal $d=v(u\mid X)$ is at most
$v(u)-b\le1$. Given the eligible set, the order and all tie-breaking rules use only public information.
Sellers skipped for nonpositive marginals can equivalently receive a zero offer, since costs are positive.

\smallskip
\noindent\emph{Incentives and running time.}\enspace
Fix all random choices and all reports other than that of $u$. Conditional on passing the
screen, $u$ receives at most one further offer, of at most $B$, independent of the amount
reported by $u$. After this offer the mechanism uses only the acceptance decision.
Rejecting gives zero utility. Accepting gives zero if $u$ loses and $p(u)-c(u)$ if $u$ wins.
Thus it is a dominant strategy to accept precisely when the price covers the cost, including
at the preliminary screen. In particular, a seller with $c(u)>B$ cannot gain by passing
the screen. This proves truthfulness and individual rationality for both mechanisms and
universal truthfulness for the randomized one. We count value queries and elementary
real operations, including logarithms, at unit cost, and use lists with constant-time
append operations. We assume that the applicable valuation class is specified.
\section{A Unified Randomized Budget-Feasible Mechanism}\label{sec:random}

In this section, we present a unified randomized mechanism, \Ran{}, for both monotone and
non-monotone submodular valuations, as detailed in Algorithm~1. After the preliminary screen,
\Ran{} offers at most one price to each seller, with most prices determined by the \Pricing{}
procedure shown in Algorithm~2.

A key feature of \Pricing{} is its use of a potential function to compute the price offered to a
seller $u$. Let $A$ be the set of sellers already selected as candidate winners prior to processing
$u$. The increase in the potential $(B/\alpha)\ln(\alpha f(A)+\rho V)$ upon adding $u$ determines
the offer. Thus the offer reflects the size of $u$'s marginal contribution relative to the combined
value of $A$ and the top individual seller $\us$. Even if a seller accepts the offered price $p(u)$,
the seller is selected as a candidate winner only with probability $\theta$ (Line~4 of Algorithm~2).
Setting $\theta=1$ for monotone submodular functions ensures full inclusion, while choosing
$\theta\in(0,1)$ for non-monotone functions limits the probability of including any particular seller.

With this pricing method, \Ran{} first processes all sellers in $\N\setminus\{\us\}$ to construct
a set of candidate winners $A$. If $f(A)<V$, the mechanism returns $\us$ alone with probability
$D/C$, paying the entire budget. With the remaining probability, it offers $\us$ the leftover
budget and uses the same sampling rule as in \Pricing{}. If $f(A)\ge V$, the mechanism
prices $\us$ using \Pricing{} and returns the longest affordable suffix of $A$ in order of addition.
The suffix may be the entire list. All coin tosses are independent.

\begin{figure}[htbp]
\begin{pseudocode}{1}{\Ran{} $(\alpha,\rho,\theta,C)$}
\algline{1}{$A\gets\varnothing$, \quad $D\gets C-1/\theta-\alpha$}
\algline{2}{\textbf{for each} $u\in\N\setminus\{\us\}$ \textbf{do} $A\gets\Pricing(u,A,\alpha,\rho,\theta)$}
\algline{3}{\textbf{if} $f(A)\ge V$ \textbf{then}}
\algline{4}{\ind $A\gets\Pricing(\us,A,\alpha,\rho,\theta)$}
\algline{5}{\ind $S\gets$ the longest suffix of $A$ satisfying $p(S)\le B$}
\algline{6}{\textbf{else}}
\algline{7}{\ind \textbf{with probability} $D/C$ \textbf{do}}
\algline{8}{\ind\ind $p(\us)\gets B$, \quad \textbf{return} $\{\us\}$}
\algline{9}{\ind $p(\us)\gets B-p(A)$ and offer $\us$ the price $p(\us)$}
\algline{10}{\ind \textbf{if} $\us$ accepts $p(\us)$ and $f(\us\mid A)>0$ \textbf{then}}
\algline{11}{\ind\ind \textbf{with probability} $\theta$ \textbf{do} append $\us$ to $A$}
\algline{12}{\ind $S\gets A$}
\algline{13}{\textbf{return} $S$}
\end{pseudocode}
\vspace{1.35em}

\begin{pseudocode}{2}{\Pricing{} $(u,A,\alpha,\rho,\theta)$}
\algline{1}{\textbf{if} $f(u\mid A)>0$ \textbf{then}}
\algline{2}{\ind $p(u)\gets \dfrac{B}{\alpha}\ln\!\left(1+\dfrac{\alpha f(u\mid A)}{\alpha f(A)+\rho V}\right)$ and offer $u$ the price $p(u)$}
\algline{3}{\ind \textbf{if} $u$ accepts $p(u)$ \textbf{then}}
\algline{4}{\ind\ind \textbf{with probability} $\theta$ \textbf{do} append $u$ to $A$}
\algline{5}{\textbf{return} $A$}
\end{pseudocode}
\end{figure}

The logarithmic prices satisfy $\pi(u)\le v(u\mid A)/\rho$ by $\ln(1+x)\le x$.
Consequently, when Line~9 is reached, $\pi(A)\le (v(A)-b)/\rho<1/\rho<1/2$ for our
parameters. The leftover budget is positive, and all three branches respect the budget.
The mechanism uses a linear number of value oracle queries and operations. Throughout the
paper, all terminating decimals in the parameters and guarantees denote exact rational numbers.

\begin{theorem}\label{thm:rn}
When $f$ is non-monotone submodular, Algorithm~1 achieves an approximation ratio of
$9.735$ with $\alpha=0.885$, $\rho=2.132$, $\theta=4/11$ and $C=6.195$.
\end{theorem}
\begin{theorem}\label{thm:rm}
When $f$ is monotone submodular, Algorithm~1 achieves an approximation ratio of
$3.796$ with $\alpha=0.505$, $\rho=2.045$, $\theta=1$ and $C=3.796$.
\end{theorem}

\subsection{Facts Induced by the Potential Function}\label{sec:potential}

For any seller $u$, let $A^{<}(u)$ denote the set of elements already included in $A$ before
$u$ is processed. Define $\delta(u)=v(u\mid A^{<}(u))$. For a subset $Y$ of an ordered
candidate set $A$, let $\delta(Y)=\sum_{u\in Y}\delta(u)$, always using the marginals recorded
upon insertion in $A$. In particular,
\begin{equation}\label{eq:weights}
 v(A)=b+\delta(A),\qquad v(Y)\ge b+\delta(Y).
\end{equation}
Indeed, when we add the sellers of $Y$ in the same order, the preceding sets can only become
smaller. We use the same notation for the different candidate sets in Section~\ref{sec:det}.

\begin{lemma}\label{lem:tel}
Let $Y$ be a consecutive segment of $A$ whose sellers were all added by \Pricing{} with the
same $\alpha$ and $\rho$. If $x$ is the normalized value of the prefix preceding $Y$, then
\begin{equation}\label{eq:tel}
 \delta(Y)=\frac{\rho+\alpha x}{\alpha}\left(\ee^{\alpha\pi(Y)}-1\right).
\end{equation}
\end{lemma}
\begin{proof}
Write $Y=(u_1,\ldots,u_h)$ and $x_j=x+\sum_{i=1}^j\delta(u_i)$. Line~2 of Algorithm~2 gives
\[
 \ee^{\alpha\pi(u_j)}
 =1+\frac{\alpha(x_j-x_{j-1})}{\rho+\alpha x_{j-1}}
 =\frac{\rho+\alpha x_j}{\rho+\alpha x_{j-1}}.
\]
Multiplying over $j$ gives $(\rho+\alpha x_h)/(\rho+\alpha x)$, which proves~\eqref{eq:tel}.
\end{proof}

To state the bounds used by both mechanisms, put $\lambda=1/\theta$ for the randomized
mechanism and $\lambda=\ell$ for the deterministic mechanism with $\ell$ candidate sets. Write
\begin{equation}\label{eq:constants}
 m=C-\lambda,\qquad D=m-\alpha,\qquad R=\rho+\alpha/2.
\end{equation}
The following table gives all the choices used in the proofs.
\begin{center}
\begin{tabular}{@{}lrrrrrr@{}}
\toprule
Valuation and mechanism & $\lambda$ & $C$ & $\alpha$ & $\rho$ & $D$ & $R$\\
\midrule
Monotone, both & $1$ & $3.796$ & $0.505$ & $2.045$ & $2.291$ & $2.2975$\\
Non-monotone, \Ran{} & $11/4$ & $6.195$ & $0.885$ & $2.132$ & $2.560$ & $2.5745$\\
Non-monotone, \Det{} & $3$ & $6.510$ & $0.923$ & $2.145$ & $2.587$ & $2.6065$\\
\bottomrule
\end{tabular}
\end{center}
It can be verified that
\begin{equation}\label{eq:three}
 \ee^{\alpha/m}\le 1+\frac{\alpha}{\rho+\alpha},\qquad
 D\ee^\alpha\ge C,\qquad D\rho\,\frac{\ee^\alpha-1}{\alpha}\ge C+R.
\end{equation}
The first inequality controls rejected offers around the point $v(A)=1$. The other two
control the loss from discarding an unaffordable prefix.

\begin{lemma}\label{lem:rate}
At normalized value $x$, the price $\pi$ in Algorithm~2 for a normalized marginal $0<d\le1$
satisfies
\begin{equation}\label{eq:log}
 \frac{d}{\rho+\alpha x+\alpha d/2}
 \le \pi=\frac1\alpha\ln\!\left(1+\frac{\alpha d}{\rho+\alpha x}\right)
 \le\frac{d}{\rho+\alpha x}.
\end{equation}
For the parameters above, it also satisfies
\begin{equation}\label{eq:rate}
 \frac d\pi\le
 \begin{cases}
  \alpha x+D,&0\le x\le1,\\
  mx,&x\ge1.
 \end{cases}
\end{equation}
\end{lemma}
\begin{proof}
The first assertion follows from $2w/(2+w)\le\ln(1+w)\le w$ for $w\ge0$, as is seen by
differentiation. For the second assertion, concavity of the logarithm in $d$ gives
\[
 \frac d\pi\le L(\rho+\alpha x),\qquad L(z)=\frac{\alpha}{\ln(1+\alpha/z)}.
\]
The first inequality of~\eqref{eq:three} says $L(\rho+\alpha)\le m$. Moreover
\[
 L'(z)=\frac{\alpha^2}{z(z+\alpha)\ln^2(1+\alpha/z)}\ge1,
\]
since $\ln(1+w)\le w/\sqrt{1+w}$. The difference between the right and left sides of this
last inequality is zero at $0$ and has derivative
$(\sqrt{1+w}-1)^2/[2(1+w)^{3/2}]$. Hence $L(z)-z$ is nondecreasing. For $x\le1$,
$L(\rho+\alpha x)\le m-\alpha(1-x)=\alpha x+D$. For $x\ge1$, concavity gives
\[
 \ln\!\left(1+\frac{\alpha}{\rho+\alpha x}\right)
 \ge \ln\!\left(1+\frac{1}{x}\frac{\alpha}{\rho+\alpha}\right)
 \ge \frac1x\ln\!\left(1+\frac{\alpha}{\rho+\alpha}\right),
\]
which proves the second case.
\end{proof}

\subsection{Proof Sketch of Theorem~\ref{thm:rn}}\label{sec:rproof}

Let $E_1$ be the event that Lines~4--5 of Algorithm~1 are executed and $E_2$ the
event that Line~8 is executed.
Consider a virtual execution that shares all the sampling decisions of \Ran{} but always
skips Lines~7--8 when $E_1$ fails. Denote its final candidate set by $\At$, and let $X=v(\At)$.
Thus $\At=A$ on $E_1$. We draw the sampling coin for $\us$ independently of the coin of Line~7,
even on $E_2$. This gives a well-defined virtual set on every outcome.

For $u\in O$, set $W_u=1$ if $u$ has a positive marginal, accepts its offer in the virtual
execution and is discarded by the sampling step. Set $W_u=0$ otherwise, including for all
$u\notin O$. To bound the sum of normalized marginal gains of rejecting sellers in $O$, put
\begin{equation}\label{eq:F}
 F=
 \begin{cases}
   \min\{mX,\alpha X+R\}, & E_1,\\
   \alpha X+D, & \neg E_1 .
 \end{cases}
\end{equation}
We give the proofs of the next four lemmas in Appendix~\ref{app:random}.

\begin{lemma}\label{lem:rejections}
For every virtual execution, $v(O\cup\At)\le X+F+\sum_{u\in\N}W_u\,v(u\mid\At^{<}(u))$.
\end{lemma}
\begin{lemma}\label{lem:sampling}
We have $\E[\sum_{u\in\N}W_u\,v(u\mid\At^{<}(u))]\le (1-\theta)\E[X]/\theta$.
\end{lemma}

The two lemmas account separately for sellers who reject their prices and sellers who
accept but are discarded. Taking expectations yields
\begin{equation}\label{eq:randomupper}
 \E[v(O\cup\At)]\le \E[\lambda X+F].
\end{equation}
The reason for choosing probability $D/C$ in Line~7 becomes apparent when $E_1$ fails.
The two terms of $(\lambda+\alpha)X+D$ then correspond exactly to the two possible outputs
after averaging over this coin.

\begin{lemma}\label{lem:randomsettle}
We have $\E[\lambda X+F]\le C\,\E[v(S)]$.
\end{lemma}
\begin{lemma}\label{lem:union}
For any non-negative submodular function $f$, we have
$\E[v(O\cup\At)]\ge (1-\theta)v(O)$.
\end{lemma}

Combining~\eqref{eq:randomupper} with Lemmas~\ref{lem:randomsettle} and~\ref{lem:union} gives
\[
 f(O)\le\frac{C}{1-\theta}\,\E[f(S)]
       =6.195\cdot\frac{11}{7}\,\E[f(S)]=9.735\,\E[f(S)].
\]
This proves Theorem~\ref{thm:rn}. For monotone submodular valuations, monotonicity
allows us to set $\theta=1$, as shown in Appendix~\ref{app:rm}.
\section{A Unified Deterministic Budget-Feasible Mechanism}\label{sec:det}

Recall that the randomness in Line~7 of Algorithm~1 is only invoked when the value of the
candidate winner set $A$ is smaller than $V$. This motivates a two-stage pricing strategy.
The first stage aims to construct a candidate set of value at least $V$ while keeping the
entire set affordable. Once this value is reached, the logarithmic potential function in
Algorithm~2 is used for the remaining sellers.

Another source of randomness in \Ran{} arises from the process in which sellers are added
to the candidate winner set with probability $\theta$. This suggests creating $\ell$ separate
sets $A_1,\ldots,A_\ell$, with $\ell$ close to $1/\theta$. For each seller $u$ who accepts
the offered price, we assign $u$ to exactly one of the sets, choosing a set that maximizes
the marginal gain. This choice will also bound the loss due to sellers placed in the other sets.

Combining these ideas, we propose our deterministic BFM, denoted by \Det{}, shown in
Algorithm~3. Set $\ell=1$ for monotone valuations and $\ell=3$ for general non-negative
submodular valuations. Use the corresponding row of the table in Section~\ref{sec:potential}
with $\lambda=\ell$, and let
\begin{equation}\label{eq:parameters}
 \eta=\begin{cases}1,&\ell=1,\\3/2,&\ell=3,\end{cases}
 \qquad t=1-\frac{1}{\eta C},\qquad s=\frac{1}{mt}.
\end{equation}
We process sellers other than $\us$ in nonincreasing order of $\lfloor 2000\,v(u)\rfloor$,
breaking ties by a fixed public order. The only property of this order that we need is that a
later seller's individual value exceeds an earlier seller's by at most $V/2000$. The indices
range from $0$ to $2000$, so this order can be constructed in linear time by placing sellers
in lists indexed by these integers.

\smallskip
\noindent\emph{The first pricing stage.}\enspace
Let $\phi(u)$ maximize $v(u\mid K_i)$ over $i\in[\ell]$, where $[\ell]=\{1,\ldots,\ell\}$.
Write $x=v(K_{\phi(u)})$ and $d=v(u\mid K_{\phi(u)})$. Skip $u$ if $d\le0$. Otherwise
offer $u$ the price
\begin{equation}\label{eq:p1}
 p(u)=B\frac{d}{m\max\{t,x\}},
\end{equation}
and append $u$ to $K_{\phi(u)}$ if the offer is accepted. We refer to this operation as
$\textsc{First}(u)$ in Algorithm~3. For $x\le t$ the price is simply $Bsd$. Above $t$ the
price per unit of marginal gain decreases with $x$. We stop this stage as soon as the maximum
value among $K_1,\ldots,K_\ell$ reaches $V$.

If the first stage ends below $V$, we return the single seller $\us$ at price $B$ whenever
the maximum value is below $tV$. Otherwise we apply the same first-stage rule once to
$\us$ and return the most valuable resulting set. The latter branch ends here even if
$\us$ raises the maximum value above $V$.

\begin{figure}[htbp]
\begin{pseudocode}{3}{\Det{} $(\ell)$}
\algline{1}{Set $\alpha,\rho,C$ as in Section~\ref{sec:potential} and $m,D,R,\eta,t,s$ by~\eqref{eq:constants} and~\eqref{eq:parameters}.}
\algline{2}{$(K_1,\ldots,K_\ell)\gets(\varnothing,\ldots,\varnothing)$, \quad $K^*\gets\varnothing$, \quad $\mathcal C\gets\N$}
\algline{3}{\emph{The first pricing stage}}
\algline{4}{\textbf{for each} $u\in\N\setminus\{\us\}$ in the specified order \textbf{do}}
\algline{5}{\ind $\mathcal C\gets\mathcal C\setminus\{u\}$, \quad apply $\textsc{First}(u)$ using~\eqref{eq:p1}}
\algline{6}{\ind $K^*\gets\arg\max_{K_i}f(K_i)$}
\algline{7}{\ind \textbf{if} $f(K^*)\ge V$ \textbf{then break}}
\algline{8}{\textbf{if} $f(K^*)<V$ \textbf{then}}
\algline{9}{\ind \textbf{if} $f(K^*)<tV$ \textbf{then} $p(\us)\gets B$ and \textbf{return} $\{\us\}$}
\algline{10}{\ind Apply $\textsc{First}(\us)$ and \textbf{return} $\arg\max_{K_i}f(K_i)$}
\algline{11}{$(A_1,\ldots,A_\ell)\gets(K_1,\ldots,K_\ell)$}
\algline{12}{\emph{The second pricing stage}}
\algline{13}{\textbf{for each} $u\in\mathcal C$ in the remaining order, with $\us$ last, \textbf{do}}
\algline{14}{\ind $\phi(u)\gets\arg\max_{i\in[\ell]}f(u\mid A_i)$, \quad $A_{\phi(u)}\gets\Pricing(u,A_{\phi(u)},\alpha,\rho,1)$}
\algline{15}{$q\gets\arg\max_{i\in[\ell]}f(A_i)$, \quad $A^*\gets A_q$}
\algline{16}{\textbf{if} $p(A^*)\le B$ \textbf{then return} $A^*$}
\algline{17}{\textbf{return} the best affordable choice in~\eqref{eq:choices} for $K=K_q$ and $L=A^*\setminus K$}
\end{pseudocode}
\end{figure}

\smallskip
\noindent\emph{The second pricing stage.}\enspace
The mechanism continues from $K_1,\ldots,K_\ell$, using the greedy assignment rule as
before but invoking \Pricing{} with $\theta=1$. The offers already made in the first stage
remain unchanged. Let $A^*=A_q$ be the most valuable final candidate set. If $p(A^*)>B$,
write $K=K_q$ for its first-stage prefix and $L=A^*\setminus K$ for the second-stage sellers.
Let $K^-$ be $K$ without its last seller, with $K^-=\varnothing$ if $K$ is empty.

Let $S_0$ be the longest affordable suffix of $A^*$ and $P$ the longest suffix of $L$ satisfying
$p(K)+p(P)\le B$. Let $w$ be the seller of $L$ immediately preceding $P$. Compare
\begin{equation}\label{eq:choices}
 S_0,\qquad K^-\cup L,\qquad K\cup P,\qquad K\cup\{w\}.
\end{equation}
Omit unaffordable choices and return the one with the largest sum of recorded normalized
marginals $\delta(\cdot)$. The choice $K^-\cup L$ allows us to drop the last seller of $K$
while retaining the earlier ones. The last two choices preserve all of $K$ and compare the
suffix that fits in the remaining budget with the seller that prevented us from extending it.

To see why $P$ and $w$ are well defined, observe that the normalized value of each first-stage
list is less than $1$ before its last insertion and increases by at most $1$. This also holds for
the additional offer on Line~10. Hence
\begin{equation}\label{eq:Kbudget}
 \pi(K_i)\le s\,\delta(K_i)\le 2s<1,
\end{equation}
where $s<0.486$ for $\ell=1$ and $s<0.318$ for $\ell=3$, by~\eqref{eq:parameters}.
Thus $P$ is a proper, possibly empty suffix of $L$ on Line~17. These observations
also prove budget feasibility in every branch. As $\ell$ is a constant, a constant number of
marginal queries per seller and a constant number of linear scans suffice.

\begin{theorem}\label{thm:dn}
When $f$ is non-monotone submodular, \Det{} achieves an approximation ratio of
$9.765$ with $\ell=3$, $\alpha=0.923$, $\rho=2.145$ and $C=6.510$.
\end{theorem}
\begin{theorem}\label{thm:dm}
When $f$ is monotone submodular, \Det{} achieves an approximation ratio of
$3.796$ with $\ell=1$, $\alpha=0.505$, $\rho=2.045$ and $C=3.796$.
\end{theorem}

\subsection{Proof Sketch of Theorem~\ref{thm:dn}}\label{sec:dproof}

We first establish a bound common to the two pricing stages. Let $A_1,\ldots,A_\ell$
denote the lists at the end of the part of the algorithm under consideration, and put
$X=\max_i v(A_i)$. Let $O'$ be any cost-feasible set of sellers processed up to this point.
Let $F_0\ge0$ satisfy $d/\pi(u)\le F_0$ for every positive offer rejected by a seller in $O'$.
We claim that
\begin{equation}\label{eq:charge}
 v(O')\le \eta(\ell X+F_0).
\end{equation}

Indeed, fix $i\in[\ell]$. By submodularity, for $u\in O'\setminus A_i$, the marginal
$v(u\mid A_i)$ is at most $v(u\mid A_i^{<}(u))$, which in turn is at most the marginal
on the list chosen by $\phi(u)$. Hence sellers skipped because of nonpositive marginals
contribute at most zero. A seller who rejects a positive offer has $d\le F_0\pi(u)\le
F_0c(u)/B$. For sellers accepted into $A_j$ with $j\ne i$, we charge the recorded gain
in $A_j$. Writing $U$ for the rejecting sellers with positive marginal in $O'$, we obtain
\begin{align}
 v(O'\cup A_i)
 &\le v(A_i)+\sum_{u\in O'\setminus A_i}v(u\mid A_i)\notag\\
 &\le v(A_i)+F_0\sum_{u\in U}\frac{c(u)}B+
       \sum_{j\in[\ell]\setminus\{i\}}\delta(A_j)
 \le \ell X+F_0. \label{eq:chargei}
\end{align}
For $\ell=1$, monotonicity proves~\eqref{eq:charge}. For $\ell=3$, the sets $A_i$ are
mutually disjoint. Since $(O'\cup A_i)\cap(O'\cup\bigcup_{j<i}A_j)=O'$ for $i\ge2$,
successive applications of submodularity yield
\begin{equation}\label{eq:disjoint}
 \sum_{i=1}^{\ell}v(O'\cup A_i)
 \ge(\ell-1)v(O')+v\!\left(O'\cup\bigcup_{i=1}^\ell A_i\right)
 \ge(\ell-1)v(O').
\end{equation}
Combining~\eqref{eq:chargei} and~\eqref{eq:disjoint} proves~\eqref{eq:charge} with
$\eta=\ell/(\ell-1)=3/2$.

\begin{lemma}\label{lem:noswitch}
If \Det{} finishes without entering the second pricing stage, then $v(O)\le\eta C v(S)$.
\end{lemma}

If the second stage is reached, $X=v(A^*)\ge1$. In the first stage
$d/\pi(u)=m\max\{t,x\}\le m$. By Lemma~\ref{lem:rate}, in the second stage
$d/\pi(u)\le\min\{mX,\alpha X+R\}$, since the chosen list has current value $x\le X$.
The same bound covers the first stage because $\alpha+R\ge m$. Thus, with $O'=O$,
\eqref{eq:charge} gives
\begin{equation}\label{eq:target}
 v(O)\le \eta C\min\{X,H(X)\},\qquad
 H(X)=\frac{(\ell+\alpha)X+R}{C}.
\end{equation}
If $A^*$ is affordable, the first term suffices. The next lemma handles the remaining case.

\begin{lemma}\label{lem:switch}
If \Det{} enters the second pricing stage and $p(A^*)>B$, then $v(S)\ge H(X)$.
\end{lemma}

The difficulty in Lemma~\ref{lem:switch} is that the shortest suffix exceeding the budget
can contain sellers from both stages. The identity in Lemma~\ref{lem:tel} only applies to the
second-stage part. We reserve the actual first-stage payments and use the potential function
to determine how much of the second stage can be purchased with the remaining budget.
The proof in Appendix~\ref{app:det} treats the two stages separately.

Lemmas~\ref{lem:noswitch} and~\ref{lem:switch} and~\eqref{eq:target} give
$f(O)\le (3/2)\cdot6.510 f(S)=9.765 f(S)$, proving Theorem~\ref{thm:dn}.
The monotone case is given in Appendix~\ref{app:dm}.
\section{Conclusion and Future Work}

In this paper, we revisited the classical Budget-Feasible Mechanism (BFM) design problem for
submodular valuations. The randomized mechanism of~\cite{17,18} achieves a
$4$-approximation with exponential-time complexity. We break this long-standing barrier by designing both randomized and
deterministic BFMs for monotone submodular valuations, achieving approximation guarantees strictly better
than $4$ with linear-time complexity. Moreover, our BFMs are built on unified frameworks that incorporate
novel pricing techniques based on potential functions and random sampling. As a result, they are also
applicable to non-monotone submodular valuations and substantially improve upon the performance
guarantees of $64$ and $11.67$ in~\cite{5,15}, respectively.

An interesting direction for future research is to investigate lower bounds for the budget-feasible
mechanism design problem. In particular, it would be valuable to establish tight lower bounds for the case of
monotone submodular valuations, and to determine how much the bounds change for general
non-negative submodular valuations. These lower bounds need not be subject to any
computational complexity constraints and could provide deeper insights into the fundamental limitations
of BFM design.

\begingroup
\renewcommand{\refname}{Bibliography}

\endgroup

\appendix
\section{Missing Proofs from Section~\ref{sec:random}}\label{app:random}

We first recall the following result and include a proof for completeness.

\begin{lemma}[cf.\ Lemma 2.2 of~\cite{8}]\label{lem:sub}
Let $g$ be a non-negative submodular function on $2^{\N}$. If each seller belongs to a random
set $Y$ with probability at most $\theta$, then $\E[g(Y)]\ge(1-\theta)g(\varnothing)$.
The inclusion events need not be independent.
\end{lemma}
\begin{proof}
Order the sellers so that $p_i=\Pr[u_i\in Y]$ is nonincreasing. Write $T_i=\{u_1,\ldots,u_i\}$,
$T_0=\varnothing$, and $p_{n+1}=0$, where $n=|\N|$. When adding the members of $Y$ in this
order, the marginal of $u_i$ is at least $g(T_i)-g(T_{i-1})$ if $u_i\in Y$. Thus
\begin{align*}
 \E[g(Y)]&\ge g(\varnothing)+\sum_{i=1}^n p_i\bigl(g(T_i)-g(T_{i-1})\bigr)\\
 &=(1-p_1)g(\varnothing)+\sum_{i=1}^n(p_i-p_{i+1})g(T_i)
 \ge (1-\theta)g(\varnothing).
\end{align*}
The assertion is immediate for an empty ground set.
\end{proof}

\subsection{Proof of Theorem~\ref{thm:rm}}\label{app:rm}

\begin{proof}
When $f$ is monotone, $v(O\cup\At)\ge v(O)$ for every outcome. Lemmas~\ref{lem:rejections}--\ref{lem:randomsettle}
hold for $\theta=1$, in which case $W_u=0$ for every $u$. By~\eqref{eq:randomupper},
\[
 v(O)\le \E[v(O\cup\At)]\le \E[X+F]\le 3.796\,\E[v(S)].
\]
Multiplying by $V$ proves the theorem. Even when $\theta=1$, the choice in Line~7
of Algorithm~1 is randomized.
\end{proof}

\subsection{Proof of Lemma~\ref{lem:rejections}}

\begin{proof}
Throughout this proof $p$ and $\pi$ refer to the offers in the virtual execution.
Write $d_u=v(u\mid\At^{<}(u))$ and let $U$ consist of the sellers in $O$ with $d_u>0$
who reject their offers. Any seller in $O\setminus\At$ with a positive
marginal at its turn is either in $U$ or discarded by sampling. A nonpositive marginal cannot
increase as the candidate set grows. Consequently,
\begin{equation}\label{eq:rej}
 v(O\cup\At)-X\le\sum_{u\in O\setminus\At}v(u\mid\At)
 \le\sum_{u\in U}d_u+\sum_{u\in\N}W_ud_u.
\end{equation}
We prove $d_u/\pi(u)\le F$ for $u\in U$.

\smallskip
\noindent\emph{Case 1. Event $E_1$ occurs.}\enspace
Here $X\ge1$ and every positive offer uses Algorithm~2. At the time of an offer the current
value $x$ is at most $X$. By~\eqref{eq:log}, $d_u/\pi(u)\le\alpha X+R$. If $x\le1$,
\eqref{eq:rate} gives $d_u/\pi(u)\le\alpha+D=m\le mX$. If $x>1$, it gives
$d_u/\pi(u)\le mx\le mX$. These are the two bounds defining $F$ on $E_1$.

\smallskip
\noindent\emph{Case 2. Event $E_1$ does not occur.}\enspace
Before processing $\us$, every current value satisfies $x<1$, so~\eqref{eq:rate} gives
$d_u/\pi(u)\le\alpha x+D\le\alpha X+D$ for all other sellers in $U$. At Line~9 of the
virtual execution, $\pi(\us)>1/2$ by the budget calculation in Section~\ref{sec:random}.
If $\us\in U$, then $d_{\us}/\pi(\us)<2<D$. This covers every rejection in the second case.

Since $p(u)<c(u)$ for $u\in U$ and $U\subseteq O$, in either case
$\sum_{u\in U}d_u\le F\sum_{u\in U}c(u)/B\le F$. Substitution into~\eqref{eq:rej}
completes the proof.
\end{proof}

\subsection{Proof of Lemma~\ref{lem:sampling}}

\begin{proof}
Let $Z_u$ indicate membership in $\At$ and write $d_u=v(u\mid\At^{<}(u))$.
Condition on the history $\mathcal H_u$ up to the offer to $u$, including $d_u$ and the
response, if any, but excluding the independent sampling coin for $u$.
If $u\in O$ has a positive marginal and accepts its offer, then $Z_u$ and $W_u$ have
conditional expectations $\theta$ and $1-\theta$, respectively. In every other case
$W_u=0$, and $Z_ud_u\ge0$ because only positive marginals are added. It follows that
\[
 \E[W_ud_u\mid\mathcal H_u]\le
 \frac{1-\theta}{\theta}\,\E[Z_ud_u\mid\mathcal H_u].
\]
Taking expectations and summing over $u$ proves the lemma since
$\sum_u Z_ud_u=X-b\le X$.
\end{proof}

\subsection{Proof of Lemma~\ref{lem:randomsettle}}\label{app:suffix}

\begin{proof}
We first prove a suffix bound that will also be used in the deterministic mechanism.
Let $A$ be any list of normalized value $X$, and let $J$ be its shortest suffix with
$\pi(J)>1$. Suppose that all sellers in $J$ were added using the same logarithmic rule
with parameters in Section~\ref{sec:potential}. Sellers before $J$ may have received other
offers. Set $\sigma=v(A\setminus J)$, $j=\delta(J)$ and let $S_0$ be the longest
affordable suffix of $A$. Then $X=\sigma+j$. Lemma~\ref{lem:tel} gives
\begin{equation}\label{eq:suffixmass}
 j>(\rho+\alpha\sigma)\frac{\ee^\alpha-1}{\alpha}.
\end{equation}
The only seller in $J\setminus S_0$ contributes at most $1$. By~\eqref{eq:three},
\begin{align}
 C\delta(S_0)-(\lambda+\alpha)X-R
 &\ge Dj-(\lambda+\alpha)\sigma-C-R\notag\\
 &\ge (D\ee^\alpha-C)\sigma+
        D\rho\,\frac{\ee^\alpha-1}{\alpha}-C-R\ \ge\ 0.
 \label{eq:suffixbound}
\end{align}
The two coefficients of this affine lower bound explain the last two parameter
conditions in~\eqref{eq:three}.

On $E_1$ we have $A=\At$. If $\pi(A)\le1$, then $S=A$ and
$\lambda X+F\le(\lambda+m)X=Cv(S)$. If $\pi(A)>1$, then $S=S_0$ and
\[
 \lambda X+F\le(\lambda+\alpha)X+R\le C\delta(S_0)\le Cv(S)
\]
by~\eqref{eq:suffixbound} and~\eqref{eq:weights}.

On $\neg E_1$, fix the virtual execution, including the sampling coin for $\us$.
The independent coin in Line~7 returns $\{\us\}$ with probability $D/C$, and otherwise
the output is $\At$. Thus
\begin{equation}\label{eq:coin}
 C\,\E[v(S)\mid\text{virtual execution}]=D+(C-D)X
 =(\lambda+\alpha)X+D=\lambda X+F .
\end{equation}
Averaging over the virtual execution proves the lemma.
\end{proof}

\subsection{Proof of Lemma~\ref{lem:union}}

\begin{proof}
The function $g(Y)=v(O\cup Y)$ is non-negative and submodular. For every $u$, membership
in the virtual set $\At$ requires a successful sampling decision of probability $\theta$ after
a positive marginal and acceptance. This holds for $\us$ as well, since the virtual execution
skips Line~8. Hence $\Pr[u\in\At]\le\theta$. Applying Lemma~\ref{lem:sub} gives
$\E[v(O\cup\At)]\ge(1-\theta)v(O)$.
\end{proof}
\section{Missing Proofs from Section~\ref{sec:det}}\label{app:det}

\subsection{Proof of Theorem~\ref{thm:dm}}\label{app:dm}

\begin{proof}
When $f$ is monotone, take $\ell=1$ and $\eta=1$. In~\eqref{eq:chargei} we have
$v(O')\le v(O'\cup A_1)$ and the sum over the other lists is empty.
Lemma~\ref{lem:noswitch} applies if the second stage is never reached.
Otherwise~\eqref{eq:target} gives $v(O)\le C\min\{X,H(X)\}$.
If $A^*$ is affordable then $v(S)=X$, and if it is not, Lemma~\ref{lem:switch}
gives $v(S)\ge H(X)$. In all cases $f(O)\le 3.796 f(S)$.
\end{proof}

\subsection{Proof of Lemma~\ref{lem:noswitch}}

\begin{proof}
Let $x_0=\max_i v(K_i)<1$ immediately after the loop in Lines~4--7.
Each list receives only positive increments, so the value used in every earlier offer was
at most $x_0$.

If $x_0<t$, Algorithm~3 returns $\{\us\}$. Since $\us$ has not been processed in the
loop, we apply~\eqref{eq:charge} to $O'=O\setminus\{\us\}$, with $F_0=mt$ by~\eqref{eq:p1}.
Adding the contribution of $\us$ only after this comparison gives
\begin{equation}\label{eq:noswitch}
 v(O)\le v(O')+1\le 1+\eta(\ell x_0+mt)
 \le 1+\eta Ct=\eta C=\eta C v(S).
\end{equation}
The first inequality follows from submodularity and $b\ge0$.

If $x_0\ge t$, Line~10 processes $\us$ and returns the most valuable full list. Write
$X=v(S)\ge x_0$ after this last offer. Every rejected positive marginal, including that of
$\us$ if applicable, satisfies $d/\pi(u)=m\max\{t,x\}\le mX$. Applying~\eqref{eq:charge}
to $O'=O$ gives $v(O)\le\eta(\ell X+mX)=\eta C v(S)$.
\end{proof}

\subsection{Proof of Lemma~\ref{lem:switch}}\label{app:mixed}

\begin{proof}
Recall that $A^*=K\cup L$ and $\pi(A^*)>1$. By~\eqref{eq:weights} and the selection
rule in~\eqref{eq:choices}, it suffices to exhibit one affordable choice $Y$ with
$b+\delta(Y)\ge H(X)$.

\smallskip
\noindent\emph{Case 1. The second stage alone exceeds the budget.}\enspace
If $\pi(L)>1$, the shortest suffix $J$ of $A^*$ with $\pi(J)>1$ is contained in $L$.
Thus~\eqref{eq:suffixbound} applies with $\lambda=\ell$ and gives $\delta(S_0)\ge H(X)$.

\smallskip
\noindent\emph{Case 2. The second stage alone is affordable.}\enspace
Suppose that $\pi(L)\le1<\pi(A^*)$. Write
\[
 k=v(K),\qquad y=\delta(L),\qquad X=k+y,\qquad
 \beta=\frac{\ell+\alpha}{C},\qquad g=1-\beta=\frac{D}{C}.
\]
Here $0\le k\le2$. For $\ell=1$ we also know $k\ge1$. For $\ell=3$, the list $A^*$
need not be the list that triggered the second stage, so its prefix $K$ may even be empty.

For $p\in[0,1]$ define
\begin{equation}\label{eq:capacity}
 T_k(p)=\frac{\rho+\alpha k}{\alpha}\bigl(\ee^{\alpha(1-p)}-1\bigr).
\end{equation}
If a part of $K$ costs at most $p$ in normalized units, we can add any subset $Z$ of $L$
with $\delta(Z)\le T_k(p)$. Indeed, in computing the following upper bound we keep the
original recorded marginals but omit the increments of the sellers in $L\setminus Z$ from
the denominators. Each denominator can only decrease. Summing in list order gives
\begin{align}
 \pi(Z)
 &\le\sum_{u\in Z}\frac1\alpha\ln\!\left(1+
 \frac{\alpha\delta(u)}{\rho+\alpha(k+\sum_{a\in Z:\,a<u}\delta(a))}\right)\notag\\
 &=\frac1\alpha\ln\!\left(1+\frac{\alpha\delta(Z)}{\rho+\alpha k}\right).
 \label{eq:sublist}
\end{align}
Here $a<u$ means that $a$ precedes $u$ in $L$. The equality follows by the same
cancellation as in Lemma~\ref{lem:tel}. For $Z=L$ we have equality throughout.
In particular $\pi(K)\le sk$ and $\pi(A^*)>1$ imply
\begin{equation}\label{eq:overflow}
 y>T_k(sk).
\end{equation}

To determine how much of $K$ to retain, define two affine functions
\begin{equation}\label{eq:z}
 z(k)=\frac{H(k)}{g}=\frac{(\ell+\alpha)k+R}{D},\qquad
 Q(k)=z(k)-\frac{k}{2g}.
\end{equation}
Since $H(k+y)=g z(k)+\beta y$, for every $h\ge0$ we have
\begin{equation}\label{eq:threshold}
 h+y\ge H(k+y)\quad\Longleftrightarrow\quad y\ge z(k)-h/g.
\end{equation}
If $y\ge z(k)$, then $L$ alone suffices. The original suffix $S_0$ contains $L$ because
$\pi(L)\le1$, so it has recorded gain at least $y$. Assume henceforth that
\begin{equation}\label{eq:range}
 T_k(sk)<y<z(k).
\end{equation}

Note that $T_k(p)$ is affine in $k$ for any fixed $p$. Moreover, for $0\le k\le2$,
\[
 \frac{\mathrm d^2}{\mathrm dk^2}T_k(sk)
 =\alpha s\,\ee^{\alpha(1-sk)}\bigl[s(\rho+\alpha k)-2\bigr]\le0,
\]
since $s(\rho+2\alpha)<2$ for both parameter choices. Since $z(k)$ and $Q(k)$ are affine,
the differences in the interval inequalities below are concave. Hence it suffices to check
the two endpoints of each interval.

\smallskip
\noindent\emph{Small first-stage prefixes.}\enspace
For $\ell=3$ and $0\le k\le1$, we have $T_k(sk)\ge z(k)$, contradicting~\eqref{eq:range}.
For $\ell=1$ and $1\le k\le6/5$, we have
\begin{equation}\label{eq:short}
 T_k(sk)\ge\max\{1,\,2(z(k)-k)\}.
\end{equation}
Consider $P$ and $w$ from~\eqref{eq:choices}. The choice $K\cup P$ is affordable by
definition, and $K\cup\{w\}$ is affordable because $\delta(w)\le1\le T_k(sk)$.
Extending $P$ by $w$ would exceed the budget together with $K$, so~\eqref{eq:sublist}
implies $\delta(P)+\delta(w)>T_k(sk)$. Hence
\[
 k+\max\{\delta(P),\delta(w)\}
 > k+\tfrac12 T_k(sk)\ge z(k)>H(k+y),
\]
where the last inequality uses $y<z(k)$ and $\beta>0$. This proves the claim for small
prefixes.

\smallskip
\noindent\emph{The two parts of a larger prefix.}\enspace
We may now assume $k>k_0$, where $k_0=6/5$ for $\ell=1$ and $k_0=1$ for $\ell=3$.
Let $u_0$ be the last seller of $K$ and put
\[
 h_1=v(K^-),\qquad h_2=\delta(u_0),\qquad h_1+h_2=k.
\]
We have $h_1<1$ by the stopping rule and $h_2\le1$ by submodularity. Thus both
numbers lie in $[k-1,1]$.
The two parts $K^-$ and $\{u_0\}$ have normalized prices at most $s h_1$ and $s h_2$,
respectively. If we retain either part with $L$, its contribution together with $b$ is at
least the corresponding $h_i$. In particular, if $\{u_0\}\cup L$ is affordable, it is
contained in $S_0$ and we can count $h_2+y$ toward our target.

The order of the sellers gives a stronger payment bound for $u_0$. Since $k>1$ and
every singleton has normalized value at most $1$, $K^-$ is nonempty. Let $a_0$ be its
first seller. The recorded gains are positive, so $v(a_0)\le h_1$ even for a non-monotone
valuation. The public order and diminishing returns give
\[
 h_2\le v(u_0)\le v(a_0)+1/2000\le h_1+1/2000.
\]
Consequently, using~\eqref{eq:p1},
\begin{equation}\label{eq:last}
 \pi(u_0)=\frac{h_2}{m\max\{t,h_1\}}
 \le\frac1m+\frac{s}{2000}=:p_0.
\end{equation}
For both parameter choices and all $k_0\le k\le2$ we have
\begin{equation}\label{eq:two}
 T_k(p_0)\ge z(k),\qquad T_k(s)\ge z(k)-\frac{k-1}{g}.
\end{equation}
The first inequality and~\eqref{eq:range} show that $\{u_0\}\cup L$ is affordable.
If $y>T_k(s)$, the second inequality and $h_2\ge k-1$ imply
$y\ge z(k)-h_2/g$. Thus $S_0$ suffices by~\eqref{eq:threshold}.

Suppose instead that $y\le T_k(s)$. Either part of $K$ can then be purchased together
with $L$. The larger of $h_1,h_2$ is at least $k/2$, so~\eqref{eq:threshold} proves the
claim whenever $y\ge Q(k)$. Finally,
\begin{equation}\label{eq:middle}
 T_k(sk)\ge Q(k)\quad\text{for}\quad
 \begin{cases}
  6/5\le k\le3/2,&\ell=1,\\
  1\le k\le2,&\ell=3.
 \end{cases}
\end{equation}
By~\eqref{eq:overflow}, $y<Q(k)$ is therefore possible only for $\ell=1$ and $k>3/2$.
In this interval $Q(k)\le k/2$. By~\eqref{eq:threshold} at equality,
\[
 H(k+y)<H(k+Q(k))=k/2+Q(k)\le k.
\]
The choice $K\cup P$ has $b+\delta(K\cup P)\ge k$, as required. This covers all cases.
\end{proof}
\end{document}